\documentclass[a4paper,11pt]{article}
\usepackage{jinstpub}

\usepackage{graphicx}
\usepackage{subfig}
\usepackage{siunitx}
\usepackage{booktabs}
\usepackage{titlesec}
\usepackage{lineno}

\titlespacing*{\section}{0pt}{1.2ex}{0.6ex}

\title{Timing performance of a double-sided 3D silicon sensor with square electrode geometry using MIP-like laser signals}

\author[a,1]{C.~Liao\note{Corresponding author.}}
\author[b]{C.~Betancourt}
\author[a,c]{M.~Togawa}
\author[a,d]{D.~Bortoletto}
\author[e]{N.~Moffat}
\author[e]{and G.~Pellegrini}

\affiliation[a]{
International Center for Quantum-field Measurement Systems
for Studies of the Universe and Particles (QUP, WPI),
High Energy Accelerator Research Organization (KEK),\\
Oho 1-1, Tsukuba, Ibaraki 305-0801, Japan}

\affiliation[b]{
SINTEF, Smart Sensors and Microsystems,\\
Oslo, Norway}

\affiliation[c]{
IPNS, High Energy Accelerator Research Organization (KEK),\\
Tsukuba, Japan}

\affiliation[d]{
University of Oxford,\\
Oxford, United Kingdom}

\affiliation[e]{
Centro Nacional de Microelectr\'onica (CNM), CSIC,\\
Barcelona, Spain}

\emailAdd{liao@post.kek.jp}

\abstract{
The timing performance of a double-sided $p$-type 3D silicon sensor produced by the Centro Nacional de Microelectr\'onica (CNM), with a square electrode geometry and an inter-electrode spacing of \SI{30}{\micro\meter}, is investigated using a \SI{1064}{\nano\meter} infrared laser and a custom two-stage wideband readout. Previous measurements with a $^{90}$Sr source on a separate sensor sample of the same nominal geometry provide an approximate minimum-ionizing-particle-like reference for the integrated laser signal. At an applied voltage of \SI{50}{\volt}, an average local timing resolution of \SI{34.2}{\pico\second} is obtained over 77 scan positions with a mean integrated laser signal at the calibration position approximately 96\% of the reference. The estimated combined timing resolution, including spatial variations of the mean crossing time, is \SI{36.1}{\pico\second} for equal weighting of the sampled positions. These results demonstrate the potential of double-sided 3D silicon sensors for fast timing applications.
}
\begin{document}
\maketitle
\flushbottom
\section{Introduction}
\label{sec:introduction}

The High-Luminosity Large Hadron Collider (HL-LHC)
will operate with a nominal bunch-crossing frequency
of 40~MHz and up to approximately 200 proton--proton
interactions per bunch crossing.
The resulting high-pileup and high-radiation environment
presents significant challenges for particle tracking
and event reconstruction.
Additional timing information could improve pileup
mitigation and event reconstruction in future
tracking detectors.

Low Gain Avalanche Detectors (LGADs)~\cite{b1,b2,b3}
can achieve timing resolutions below 50~ps through
internal charge multiplication.
However, radiation-induced acceptor removal in the
gain layer can degrade their performance, despite
mitigation techniques such as carbon
co-implantation~\cite{b4}.
Conventional 3D silicon sensors offer an alternative
approach to achieving precise timing without
relying on an avalanche gain layer.
Their inter-electrode spacing is decoupled from the
sensor thickness~\cite{b5}, enabling short carrier
drift distances, fast charge collection, and high
radiation tolerance~\cite{b6}.
Nevertheless, spatial variations in the electric
and weighting fields can lead to position-dependent
timing responses.

In our recent study~\cite{Liao2026_3D}, the influence
of electrode geometry and inter-electrode spacing
on the timing performance of three double-sided
$p$-type 3D silicon sensors produced by the Centro Nacional
de Microelectr\'onica (CNM) was
systematically investigated.
Among these devices, the sensor with a square
electrode geometry and an inter-electrode spacing
of \SI{30}{\micro\meter}, referred to as Square30,
exhibited the best overall timing performance at
the highest applied voltage, with a combined
timing resolution of approximately 45~ps.
The mean integrated laser signal corresponded to
approximately 82\% of its $^{90}$Sr reference.

The present study focuses on a different Square30 sample
with the same nominal geometry, using newly acquired
laser measurements with an integrated signal closer to the
minimum-ionizing-particle-like (MIP-like) reference
previously established with a $^{90}$Sr source.
A two-dimensional laser scan is performed over
77 positions with a spatial step of
\SI{5}{\micro\meter}.
The spatial distributions of the local timing
resolution and the mean threshold-crossing time
are investigated to evaluate the timing uniformity
and combined timing resolution.
This study complements the systematic geometry
comparison reported in Ref.~\cite{Liao2026_3D}.

\section{Sensor}
\label{sec:sensors}

\begin{figure}[htbp]
    \centering
    \subfloat[]{%
        \includegraphics[width=0.65\linewidth]{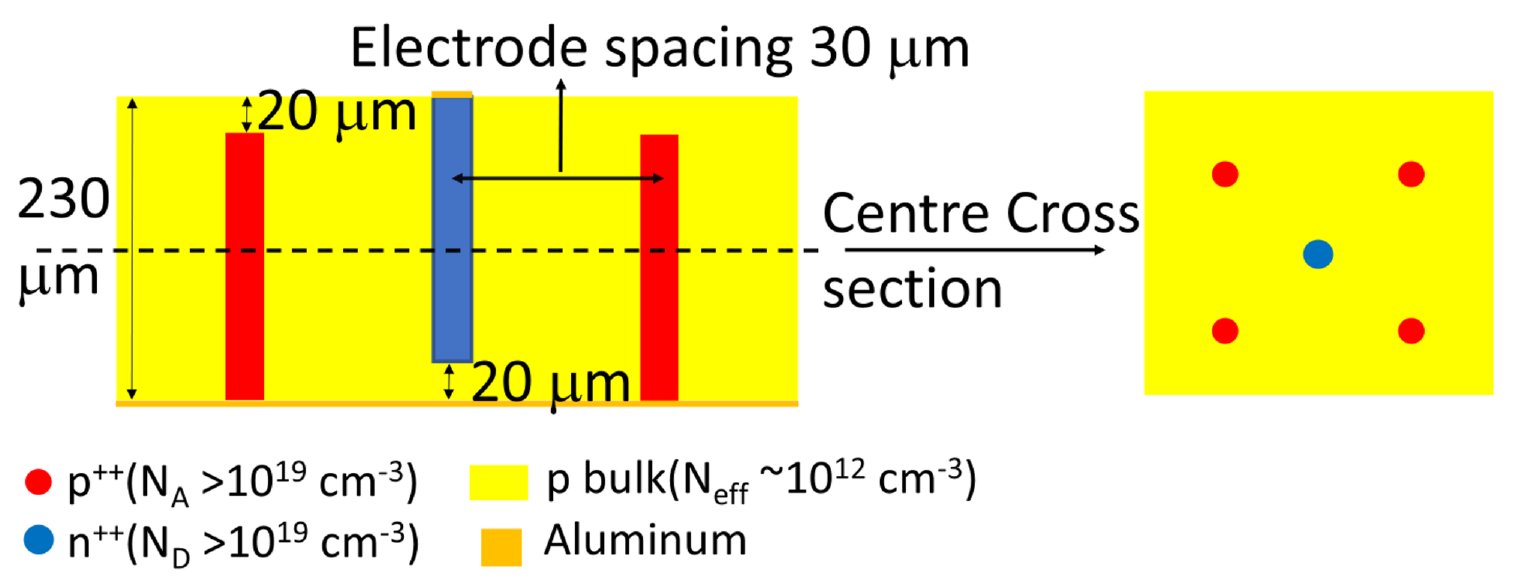}}%
    \hspace{0.04\linewidth}
    \subfloat[]{%
        \includegraphics[width=0.23\linewidth]{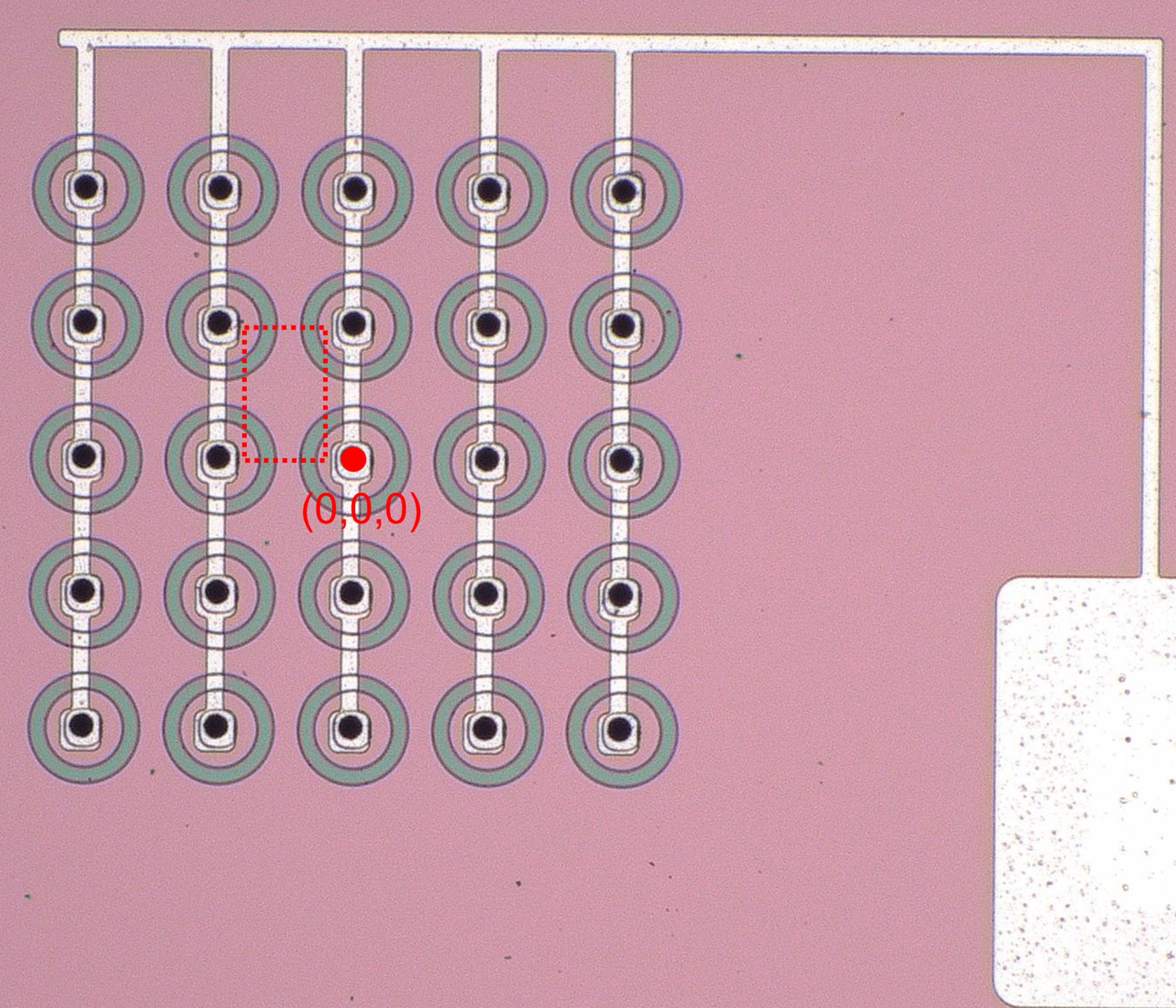}}
    \caption{Schematic illustration and microscope image of the
    double-sided 3D silicon sensor with square electrode geometry
    and an inter-electrode spacing of \SI{30}{\micro\meter}.
    Adapted from Ref.~\cite{Liao2026_3D}.}
    \label{fig:microscope}
\end{figure}

The Square30 sensor was fabricated by CNM using a
double-sided 3D process~\cite{Liao2026_3D,b7}.
The $n^+$ and $p^+$ columns extend approximately
\SI{210}{\micro\meter} into a
\SI{230}{\micro\meter} thick high-resistivity
$p$-type Czochralski silicon substrate from
opposite sides.
The sensor consists of a $5\times5$ cell matrix
with a square electrode arrangement and a nominal
inter-electrode spacing of \SI{30}{\micro\meter}.
Figure~\ref{fig:microscope} shows the device
structure and front-side optical image.
Further device parameters are given in
Ref.~\cite{Liao2026_3D}.

\section{Experimental setup and readout}
\label{sec:setup}

The measurements use the laser setup and two-stage
wideband readout described in Ref.~\cite{Liao2026_3D}.
A \SI{1064}{\nano\meter} picosecond-pulsed infrared
laser (NKT Photonics), operating at a repetition
rate of 1~MHz and focused to approximately
$2\times2~\si{\micro\meter^2}$, provides localized
excitation at room temperature.
Waveforms are recorded with an 8~GHz LeCroy WavePro
804HD oscilloscope, using the laser synchronization
output as the timing reference.
A timing-reference jitter of approximately 5~ps
was previously reported for the infrared laser setup, as discussed in
Ref.~\cite{Liao2026_3D}.

\begin{figure}[htbp]
\centering
\includegraphics[width=0.8\linewidth]{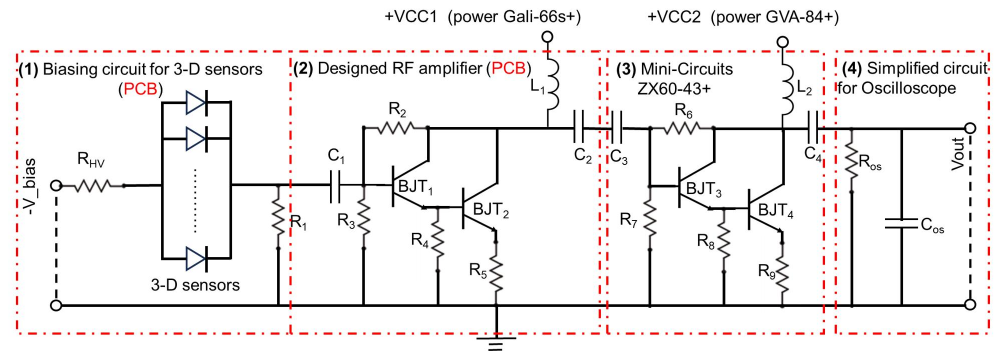}
\caption{Readout and biasing scheme, reproduced from Ref.~\cite{Liao2026_3D}.}
\label{fig:readout}
\end{figure}

Figure~\ref{fig:readout} shows the readout and
biasing circuit.
All voltages reported in this work are externally
applied voltages.
Details of the conversion from the applied voltage
to the effective sensor bias voltage, as well as
the current--voltage (I--V) characteristics,
amplifier characterization and noise measurements,
can be found in Ref.~\cite{Liao2026_3D}.

\section{Laser calibration and timing analysis}
\label{sec:measurements}

\begin{figure}[htbp]
\centering
\subfloat[]{\includegraphics[width=0.46\linewidth]{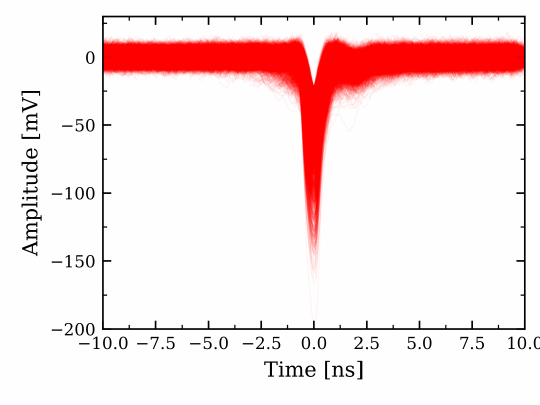}}\hfill
\subfloat[]{\includegraphics[width=0.46\linewidth]{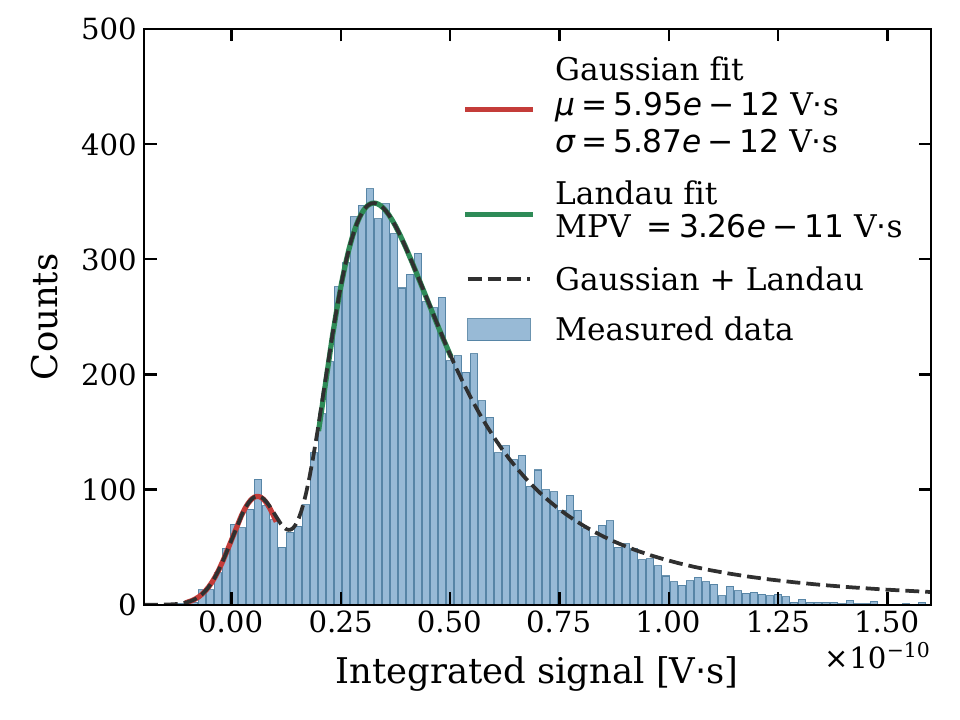}}\par\smallskip
\subfloat[]{\includegraphics[width=0.46\linewidth]{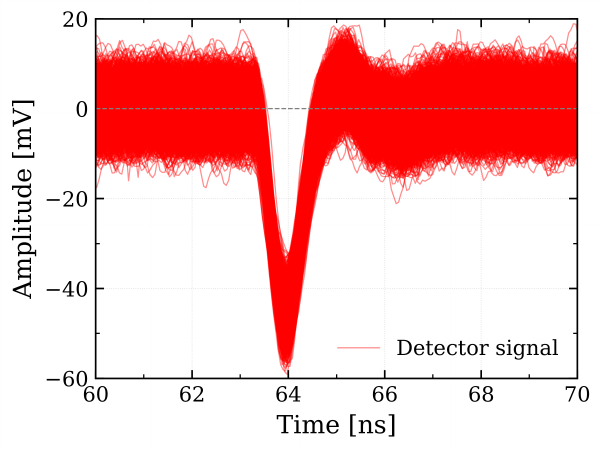}}\hfill
\subfloat[]{\includegraphics[width=0.46\linewidth]{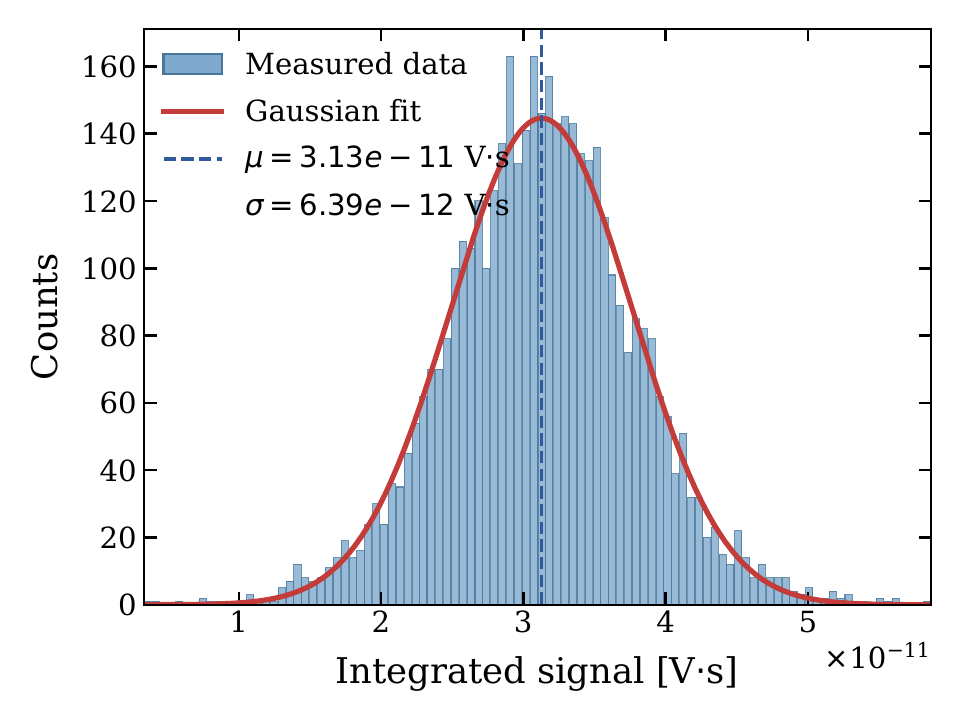}}\par\smallskip
\subfloat[]{\includegraphics[width=0.46\linewidth]{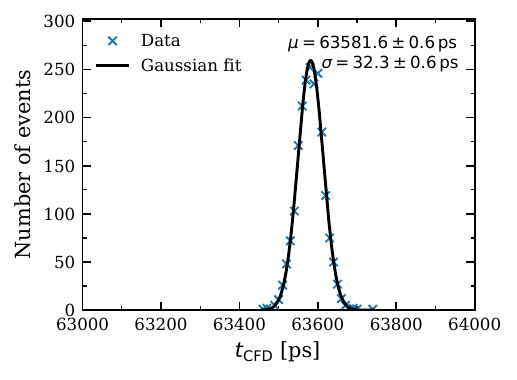}}\hfill
\subfloat[]{\includegraphics[width=0.43\linewidth]{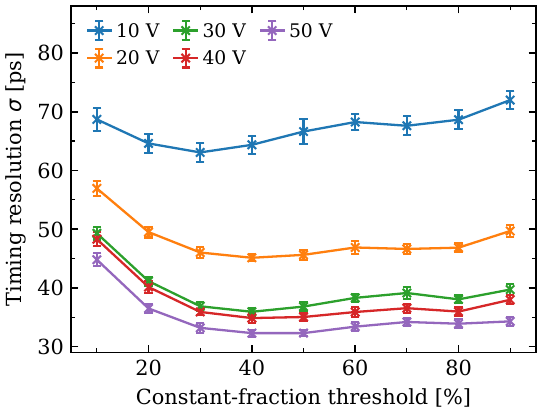}}
\caption{
Signal calibration and timing analysis for Square30 samples of the same nominal geometry.
(a) Representative $^{90}$Sr waveforms and
(b) their integrated-signal distribution, using
data from Ref.~\cite{Liao2026_3D}.
(c) Newly measured laser-induced waveforms from a different Square30 sample and
(d) their integrated-signal distribution at
$(x,y,z)=(-10,0,0)~\si{\micro\meter}$.
(e) Threshold-crossing time distribution and
Gaussian fit at a constant fraction of 40\%.
Panels (a)--(e) correspond to measurements at
an applied voltage of 50~V.
(f) Timing resolution versus constant-fraction
threshold from 10\% to 90\% at applied voltages
of 10--50~V.
}
\label{fig:calibration}
\end{figure}

The $^{90}$Sr calibration data for Square30 are
taken from our previous study~\cite{Liao2026_3D},
while the laser measurements were newly performed.
Approximately $10^4$ waveforms were recorded in
the previous $^{90}$Sr measurements and integrated
within $\pm2$~ns around the pulse minimum after
baseline correction.
The integrated-signal distribution was fitted
using Gaussian and Landau functions for the noise
and particle-signal components, respectively.
The Landau most probable value (MPV) of
$3.26\times10^{-11}~\si{\volt\second}$
is used as the MIP-like reference
(Figure~\ref{fig:calibration}(a,b)).

The previous $^{90}$Sr calibration and the present
laser measurements were performed on different
Square30 sensor samples with the same nominal
geometry, using the same readout PCB, amplifiers
and amplifier settings.
Possible sample-to-sample variations and differences
in wire bonding represent potential sources of
systematic uncertainty in the comparison with the
MIP-like reference.

Using the same integration window, a Gaussian fit
to the integrated laser-signal distribution at
$(x,y,z)=(-10,0,0)~\si{\micro\meter}$
yields a mean value of
$3.13\times10^{-11}~\si{\volt\second}$
(Figure~\ref{fig:calibration}(c,d)).
This corresponds to approximately 96\% of the
reference MPV, compared with 82\% in
Ref.~\cite{Liao2026_3D}.
The reference provides an approximate signal-magnitude
benchmark rather than an independent calibration
of the present sample.
Here, MIP-like refers to the integrated signal
magnitude at the calibration position rather
than equivalence of the charge-deposition process
or its fluctuations.
The reference MPV is sensitive to the trigger threshold.
Details of the calibration procedure and its
limitations are discussed in
Ref.~\cite{Liao2026_3D}.

Following the constant-fraction timing procedure
described in Ref.~\cite{Liao2026_3D}, a Gaussian
fit to the threshold-crossing time distribution
yields the mean crossing time $\mu$ and local
timing resolution $\sigma$.
Figure~\ref{fig:calibration}(e) shows a local
timing resolution of $(32.3\pm0.6)$~ps at a
constant fraction of 40\%, where the uncertainty
is statistical.
The measured resolution includes sensor
fluctuations, readout jitter and laser
timing-reference jitter, without correction
for the latter two contributions.

As shown in Figure~\ref{fig:calibration}(f),
the timing resolution improves with increasing
applied voltage and exhibits a broad minimum
near 40\% at higher applied voltages.
A constant fraction of 40\% is therefore adopted
for the subsequent spatial analysis.


\section{Spatial timing performance}
\label{sec:results}

\begin{figure}[htbp]
\centering
\subfloat[]{\includegraphics[width=0.49\linewidth]{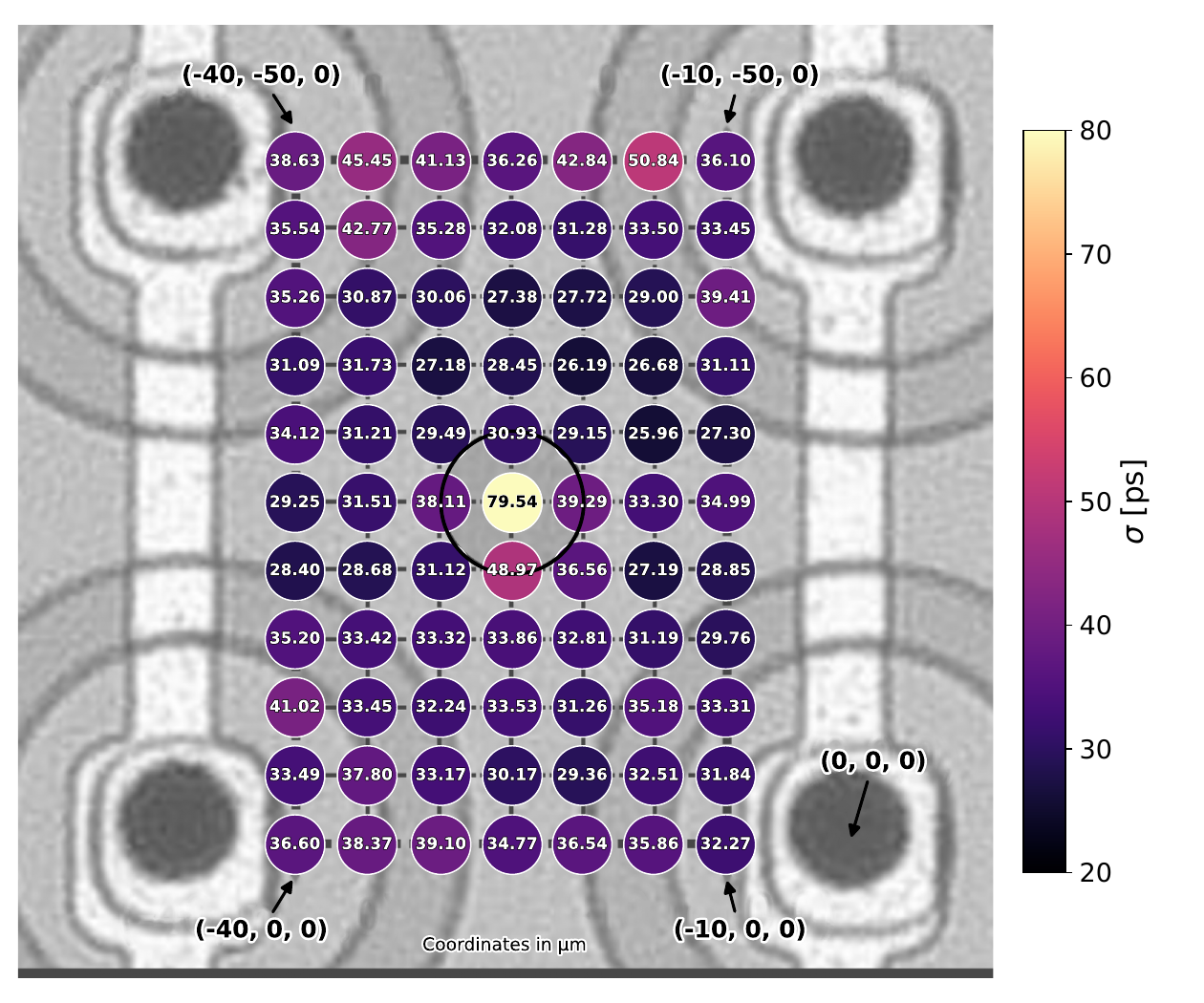}}\hfill
\subfloat[]{\includegraphics[width=0.49\linewidth]{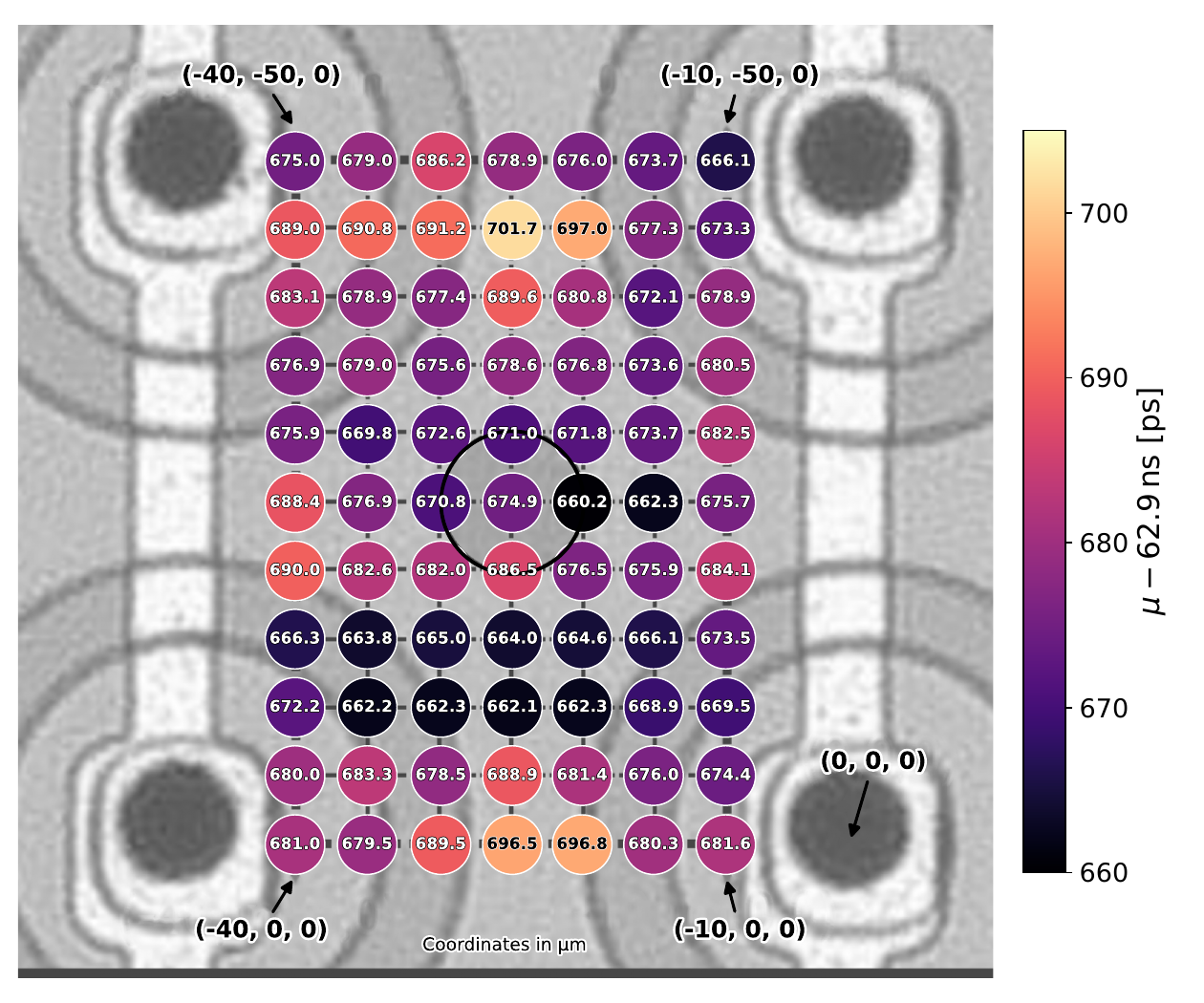}}
\caption{
Spatial timing maps of Square30 at an applied voltage of 50~V:
(a) local timing resolution $\sigma$ and
(b) mean threshold-crossing time $\mu$.
A common offset of 62.9~ns is subtracted from
$\mu$ for display.
The scan step is \SI{5}{\micro\meter}.
The central circle indicates the projected
estimated position of the backside $p^+$ electrode.
}
\label{fig:spatial_scan}
\end{figure}

At an applied voltage of 50~V, a
two-dimensional laser scan was performed over
77 positions with a spatial step of
\SI{5}{\micro\meter} along both axes.
The scanned region covers
$x=-40$ to $-10~\si{\micro\meter}$ and
$y=-50$ to $0~\si{\micro\meter}$.
The scanned region was selected to include
positions close to both the $n^+$ and $p^+$
columns, as well as regions between the electrodes.
Figure~\ref{fig:spatial_scan} shows the spatial
distributions of the local timing resolution
$\sigma$ and mean threshold-crossing time $\mu$,
overlaid on the microscope image.

As shown in Figure~\ref{fig:spatial_scan}(a),
the local timing resolution ranges from
26.0 to 79.5~ps, with an arithmetic mean
$\overline{\sigma}$ of 34.2~ps and a spatial
standard deviation $s_\sigma$ of 7.2~ps.
Approximately 90\% of the scanned positions
exhibit a timing resolution below 40~ps.
The largest value occurs at
$(x,y)=(-25,-25)~\si{\micro\meter}$,
near the projected centre of the backside
$p^+$ electrode.
This localized degradation may be associated
with spatial variations in the electric and
weighting fields and charge-collection geometry.

The mean threshold-crossing time
(Figure~\ref{fig:spatial_scan}(b))
varies by 41.5~ps across the scanned region,
with a spatial standard deviation $s_\mu$
of 9.1~ps.
This variation represents position-dependent
timing offsets rather than event-to-event
fluctuations at a fixed position.

Following Ref.~\cite{Liao2026_3D}, assuming equal
probabilities at all sampled positions and
without position-dependent timing correction,
the combined timing resolution is given by

\begin{equation}
\label{eq:combined_resolution}
\sigma_{\mathrm{combined}}^2
=
\frac{1}{N}\sum_{i=1}^{N}\sigma_i^2+s_\mu^2
=
\overline{\sigma}^{\,2}+s_\sigma^2+s_\mu^2,
\end{equation}

where $N$ is the number of sampled positions,
$\sigma_i$ is the local timing resolution at
position $i$, and the spatial standard deviations
are calculated with normalization $1/N$.

All 77 scanned positions are included in the
calculation.
The root-mean-square local timing resolution,
$\sqrt{\overline{\sigma}^{\,2}+s_\sigma^2}$,
is approximately 34.9~ps.
Including the spatial variation of $\mu$
increases the combined timing resolution to
36.1~ps, as summarized in
Table~\ref{tab:uniformity}.
This highlights the contribution of
position-dependent timing offsets to the
overall timing performance.
The estimated combined resolution assumes equal
weighting of the 77 sampled positions and
characterizes the selected scan region under
the present laser measurement conditions,
rather than the entire sensor cell.

Compared with the combined timing resolution of
approximately 45~ps reported in
Ref.~\cite{Liao2026_3D}, the present measurement
yields an improved value of 36.1~ps.
The larger laser-induced signal is expected to
reduce electronic timing jitter.
However, the improvement cannot be attributed
solely to the increased signal amplitude, since
sample-to-sample variations, other measurement
conditions and spatial sampling may also influence
the measured timing performance.

\begin{table}[htbp]
\centering
\caption{
Summary of the spatial timing measurements at an
applied voltage of 50~V for the 77
sampled positions.
}
\label{tab:uniformity}
\begin{tabular}{lc}
\toprule
Quantity & Value \\
\midrule
Minimum local resolution [ps] & 26.0 \\
Maximum local resolution [ps] & 79.5 \\
Positions with $\sigma<40$~ps & 69/77 \\
Mean local resolution $\overline{\sigma}$ [ps] & 34.2 \\
Spatial standard deviation $s_\sigma$ [ps] & 7.2 \\
Spatial standard deviation $s_\mu$ [ps] & 9.1 \\
Combined resolution $\sigma_{\mathrm{combined}}$ [ps] & 36.1 \\
\bottomrule
\end{tabular}
\end{table}

\section{Conclusion}
\label{sec:conclusion}

The timing performance of a double-sided $p$-type
3D silicon sensor with a square electrode geometry
and an inter-electrode spacing of
\SI{30}{\micro\meter} was investigated using a
\SI{1064}{\nano\meter} infrared laser.

Compared with our previous study~\cite{Liao2026_3D},
the present measurements were performed on a different
Square30 sample with an integrated laser signal closer
to the previously established MIP-like reference.
At an applied voltage of 50~V, with a mean
integrated laser signal corresponding to 96\%
of the reference MPV at the calibration position,
an average local timing resolution of 34.2~ps
was obtained over 77 scanned positions.
Approximately 90\% of the sampled positions
exhibit a timing resolution below 40~ps.
Taking into account the spatial variations of
both $\sigma$ and $\mu$, the estimated combined
timing resolution is 36.1~ps, assuming equal
probabilities at all sampled positions.

These results demonstrate the potential of
double-sided 3D silicon sensors as an alternative
approach to precise timing without relying on
an avalanche gain layer.
Further measurements with charged particles
and irradiated sensors are needed to evaluate
their performance for future particle tracking
detectors.

\acknowledgments

This work was supported in part by the Spanish Ministry of
Science, Innovation and Universities through the Nuclear
and Particle Physics program under project
PID2024-158059NB-C32.
This work also made use of the Spanish ICTS Network
MICRONANOFABS, partially supported by MINECO.

\end{document}